\pdfoutput=1
\documentclass[12pt]{article}

\usepackage{newtxtext,newtxmath}

\usepackage{graphicx}

\usepackage[letterpaper,margin=1in]{geometry}

\renewenvironment{abstract}
	{\quotation}
	{\endquotation}

\date{}

\makeatletter
\renewcommand{\fnum@figure}{\textbf{Figure \thefigure}}
\renewcommand{\fnum@table}{\textbf{Table \thetable}}
\makeatother

\usepackage{scicite}

\usepackage{url}

\newcommand{\IM}{I_{\mathrm M}}
\newcommand{\IS}{I_{\mathrm S}}

\newcommand{\dd}{\mathrm d}
\newcommand{\ii}{\mathrm i}

\graphicspath{{figures/}}

\def\scititle{Observation of phase-space topology}
\title{\bfseries \boldmath \scititle}
\author{
Wenna~Zhang$^{1,2,3}$, Biye~Xie$^{1,\ast}$\and
\parbox{0.95\textwidth}{\centering\small $^{1}$School of Science and Engineering, The Chinese University of Hong Kong (Shenzhen),\\ Shenzhen, Guangdong, China.}\and
\parbox{0.95\textwidth}{\centering\small $^{2}$New Cornerstone Science Laboratory, Department of Physics,\\ The University of Hong Kong, Hong Kong, China.}\and
\parbox{0.95\textwidth}{\centering\small $^{3}$State Key Laboratory of Optical Quantum Materials,\\ The University of Hong Kong, Hong Kong, China.}\and
\small$^\ast$Corresponding author. Email: xiebiye@cuhk.edu.cn
}

\begin{document}
\maketitle

\begin{abstract} \bfseries \boldmath
Topological physics rests on the bulk--boundary correspondence, whereby a momentum-space invariant dictates boundary modes in real space. The mode--shell correspondence instead defines topology in phase space, equating the signed number of enclosed modes with an invariant on the enclosing shell. Nevertheless, this correspondence has not yet been observed. Here we observe phase-space topology in acoustic lattices, where every bulk winding number vanishes, yet mid-gap modes of opposite chirality coincide in real space and are separated only in phase space. From the measured responses, we reconstruct the phase-space symbol, whose winding along each shell matches the chirality of the enclosed modes. Phase-space-resolved sources at a single position selectively excite modes of either chirality. These results establish phase space as an experimental setting for topological physics.
\end{abstract}

\noindent
Topological phases have reshaped the physics of matter and waves, replacing local order parameters with global invariants that guarantee quantized responses and protected states~\cite{SSH1979,Haldane1988,HasanKane2010,QiZhang2011,TKNN1982,Hatsugai1993}. Central to this paradigm is the bulk--boundary correspondence, whereby a momentum-space invariant dictates modes at a real-space boundary~\cite{TKNN1982,Hatsugai1993,JackiwRebbi1976,Delplace2017Equatorial}. Extended from electronic insulators and superconductors to photonic, acoustic and mechanical platforms~\cite{KaneLubensky2014,Wang2009Photon,Rechtsman2013,Yang2015Acoustics,He2016AcousticTI,Lu2017Valley,HaldaneRaghu2008,Lu2014Photonics,Ozawa2019,Ma2019Acoustics}, it has been generalized to reveal new classes of states. Higher-order topology confines modes to corners and hinges~\cite{Qi2020AcousticQuadrupole,Xue2019Kagome,Ni2019Chiral,Benalcazar2017,SerraGarcia2018,Peterson2018}, while bulk--defect and bulk--disclination correspondences bind modes and fractional charge to topological and crystalline defects~\cite{TeoKane2010,Liu2021}. More recently, the bulk--spatiotemporal vortex correspondence has linked Chern-number changes to frequency--momentum phase vortices~\cite{Zhang2025}, and in time-varying media a temporal counterpart binds states to boundaries in time through momentum-gap invariants~\cite{Lustig2018,Ren2025,Feis2025,Xiong2025,Tong2025,LiMW2025}. Each new correspondence has thus established a distinct mechanism for discovering topological states.

In these correspondences, however, position and momentum enter separately. Quantum mechanics offers an instructive precedent for treating them jointly. Whereas its conventional formulation describes a state by a wavefunction in real or momentum space, Wigner and Moyal recast the theory in phase space, representing each state by a single function of both variables~\cite{Wigner1932,Groenewold1946,Moyal1949}. Though formally equivalent, this representation exposes nonclassicality as negative values invisible in the position or momentum distribution alone, and has proved indispensable to quantum optics, semiclassical dynamics, quantum transport and quantum-state tomography~\cite{Hillery1984,Lvovsky2009}. In topology, phase space likewise underlies the Atiyah--Singer index theorem, a central achievement of twentieth-century mathematics. The theorem equates the signed number of zero modes of an elliptic operator with a topological invariant of its symbol, a function of position and momentum~\cite{Atiyah1963}. By fixing this number against smooth deformations, such index theorems underpin the chiral anomaly, defect-bound zero modes and, ultimately, the bulk--boundary correspondence itself~\cite{JackiwRebbi1976,Fujikawa1979,Callias1978,Kellendonk2002}. Although these phenomena are conventionally characterized in real or momentum space alone, their topology thus originates in phase space.

In 2024, Jezequel and Delplace formulated the mode--shell correspondence~\cite{JezequelDelplace2024,JezequelDelplace2025}, equating the signed number of modes within a phase-space region with an invariant on its enclosing gapped shell. Treating position and momentum on equal footing, this framework unifies the bulk--boundary correspondence, higher-order topology and bulk--defect index theorems through distinct shell geometries~\cite{JezequelDelplace2024,JezequelDelplace2025,Martinez2026}. More importantly, it captures modes that the bulk winding numbers cannot count. Specifically, modes of opposite chirality can coincide in real space, so that their chiralities cancel there. In a bulk-trivial host, the defect index and momentum-unresolved real-space invariants then vanish together with the bulk winding numbers~\cite{TeoKane2010,BiancoResta2011,Loring2015,Cerjan2023Local}, whereas separate phase-space shells assign each mode a nonzero integer. Nevertheless, the mode--shell correspondence has not yet been demonstrated. Because spatial inhomogeneity precludes Bloch-band tomography, measuring a shell invariant requires reconstructing the Hamiltonian in amplitude and phase with simultaneous resolution in position and momentum, posing a formidable experimental challenge.

\begin{figure}[p]
\centering
\includegraphics[width=1\textwidth]{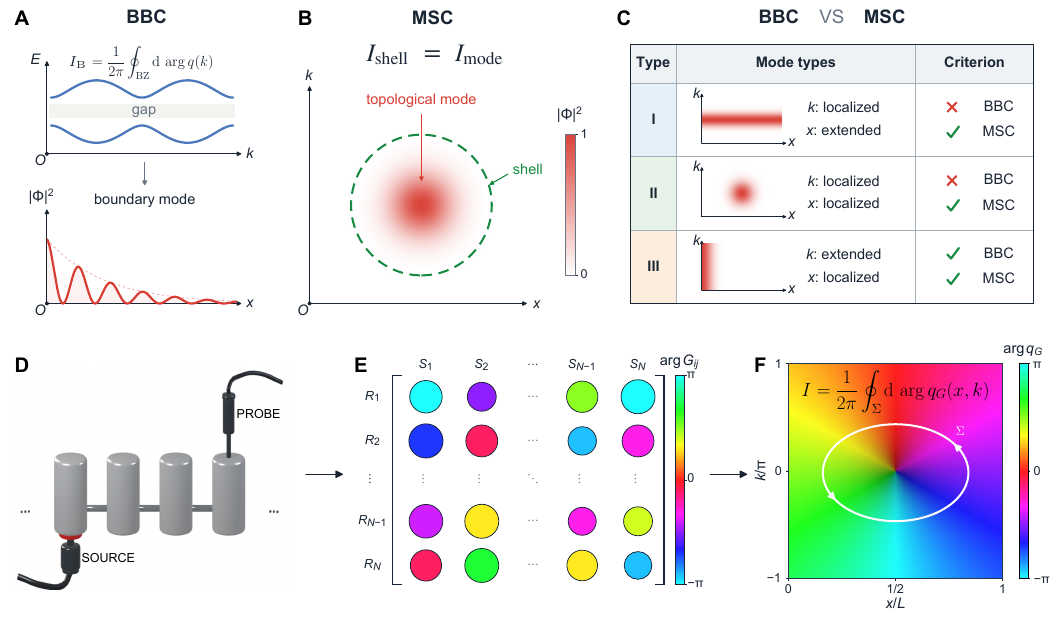}
\caption{\textbf{From bulk--boundary to phase-space mode--shell correspondence.} (\textbf{A}) Conventional bulk--boundary correspondence (BBC), where a bulk winding number $I_{\mathrm B}$ across a gapped Brillouin zone (BZ) predicts a real-space boundary mode $|\Phi|^2$ near the interface. (\textbf{B}) Mode--shell correspondence in $(x,k)$ phase space. The mode index $I_{\mathrm{mode}}$ of a localized mode equals the shell invariant $I_{\mathrm{shell}}$ evaluated along an enclosing gapped contour. Red shading shows the mode intensity $|\Phi|^2$, and the green dashed line marks the contour. (\textbf{C}) Comparison of BBC and MSC for modes localized in momentum only (I), in both position and momentum (II), or in position only (III). (\textbf{D}) Site-resolved acoustic source--probe measurement in a chain. (\textbf{E}) Complex response matrix $G_{ij}$ between sources $S_j$ and receivers $R_i$, with dot colour and size encoding $\arg G_{ij}$ and magnitude. (\textbf{F}) Reconstructed chiral-block phase $\arg q_G(x,k)$, whose winding along an oriented shell $\Sigma$ gives the shell invariant $I$.}
\label{fig:fig1}
\end{figure}

Here we report the experimental observation of phase-space topology by demonstrating the mode--shell correspondence (Fig.~\ref{fig:fig1}). Our acoustic chains are trivial under the bulk--boundary correspondence (Fig.~\ref{fig:fig1}A), with vanishing bulk winding numbers and no end modes, yet host mid-gap modes of opposite chirality that coincide in real space and are separated only in phase space (Fig.~\ref{fig:fig1}B,C). From the complex response matrix measured between all sites (Fig.~\ref{fig:fig1}D,E), we reconstruct each chain's phase-space Hamiltonian, a procedure we term phase-space Hamiltonian tomography, and evaluate its winding along closed shells (Fig.~\ref{fig:fig1}F). Each shell yields a quantized winding, $+1$ or $-1$, matched in sign by the chirality and modal weight of the enclosed mode, and a two-dimensional lattice extends the correspondence to four modes, simulated in phase space and observed in real and momentum space. Moreover, sources at a single position selectively excite modes of either chirality, and a source of fixed momentum selects opposite sublattices at two different positions. These results establish phase space as an experimental setting for topological physics, with the bulk--boundary correspondence as one limit among many and position and momentum on equal terms, as in quantum mechanics since its inception.

\subsection*{Designing topological modes in phase space}

To realize topological modes localized in phase space (Fig.~\ref{fig:fig1}C), we consider a one-dimensional chiral-symmetric chain whose unit cell $n$ hosts sites $A_n$ and $B_n$ of sublattices $A$ and $B$, with the tight-binding Hamiltonian
\begin{equation}
H=\sum_n v_n a_n^\dagger b_n+w\sum_n\bigl(a_{n+1}^\dagger b_n-a_n^\dagger b_{n+1}\bigr)+\mathrm{h.c.},
\label{eq:hamiltonian}
\end{equation}
where $a_n^\dagger$ ($a_n$) and $b_n^\dagger$ ($b_n$) create (annihilate) excitations on $A_n$ and $B_n$, $v_n$ is the intracell coupling, and the antisymmetric intercell couplings $+w$ and $-w$ ($w>0$) connect $B_n$ to $A_{n+1}$ and $A_n$ to $B_{n+1}$, respectively. The intracell couplings sample a smooth texture, $v_n=v(x_n)$ at $x_n=na$ ($n=1,\ldots,N$), with $v(x)=V_1\cos(\pi x/L)$ for Case~1 and $V_2\cos(2\pi x/L)$ for Case~2 (Fig.~\ref{fig:fig2}A,B), where $a$ is the unit-cell spacing, $L=Na$ is the chain length and $V_1,V_2>0$ are the modulation amplitudes (Supplementary Note~1).

Because the spatially varying couplings $v_n$ break translational symmetry, no single Bloch Hamiltonian describes the chain. We therefore apply the discrete Wigner--Weyl transform~\cite{Hillery1984,JezequelDelplace2024} to Eq.~\eqref{eq:hamiltonian} to obtain the phase-space Hamiltonian symbol $H_W(n,k)=\begin{pmatrix}0 & q^*(n,k)\\ q(n,k) & 0\end{pmatrix}$ in the $(A,B)$ basis, with $q(n,k)=v_n+2\ii w\sin k$ in the chain interior (Supplementary Note~1). Here $k$ is the dimensionless wavenumber conjugate to cell displacement, characterizing local spatial oscillations rather than a conserved Bloch momentum. Replacing $v_n$ with the smooth profile $v(x)$ gives the local spectrum $E_\pm(x,k)=\pm\sqrt{v(x)^2+4w^2\sin^2 k}$, which closes only where $v(x)=0$ and $\sin k=0$. Each coupling zero $x_j$ ($x_0=L/2$ in Case~1, and $x_1=L/4$ and $x_2=3L/4$ in Case~2) thus produces two gapless points at the same position, $(x_j,0)$ and $(x_j,\pi)$. Nevertheless, these sign reversals are trivial under conventional invariants. In any uniform chain with $v\neq 0$, $q(k)$ retraces a vertical line segment without enclosing the origin (Fig.~\ref{fig:fig2}A,B, inset), so the bulk winding number $I_{\mathrm B}=\frac{1}{2\pi}\int_{-\pi}^{\pi}\partial_k\arg q(k)\,\dd k$ vanishes for both $v>0$ and $v<0$ (boxes in Fig.~\ref{fig:fig2}A,B)~\cite{Ryu2010Tenfold}. Consequently, the bulk winding difference across each zero, and thus the Teo--Kane defect index, vanishes~\cite{TeoKane2010}. Modes localized at each sign reversal are instead characterized by the local phase-space topology around each gap closing.

To implement both chains acoustically, we use vertical air-filled resonant cavities as lattice sites, with connecting channels mediating intersite couplings~\cite{Qi2020AcousticQuadrupole,Xue2019Kagome,Ni2019Chiral}. Coupling two identical cavities splits their fundamental longitudinal resonance $f_0$ into even and odd modes at $f_e$ and $f_o$. Their normalized splitting $\Delta f=(f_e-f_o)/(2f_0)$ calibrates the signed coupling, whereas their normalized mean $\tilde f=(f_e+f_o)/(2f_0)$ tracks the onsite resonance frequency (Fig.~\ref{fig:fig2}C)~\cite{Wang2023CouplingInverted}. Using this calibration, we choose the channel length $L_c$ and attachment height $H_c$ of each bond to realize the scaled couplings $v_n$ and $\pm w$ with $\tilde f\simeq1$, thereby suppressing channel-induced onsite detuning (Materials and Methods) in the 15-unit-cell chains of Cases~1 and~2 (Fig.~\ref{fig:fig2}D,E).

\subsection*{Chiral modes and their shell invariants}

\begin{figure}[p]
\centering
\includegraphics[width=1\textwidth]{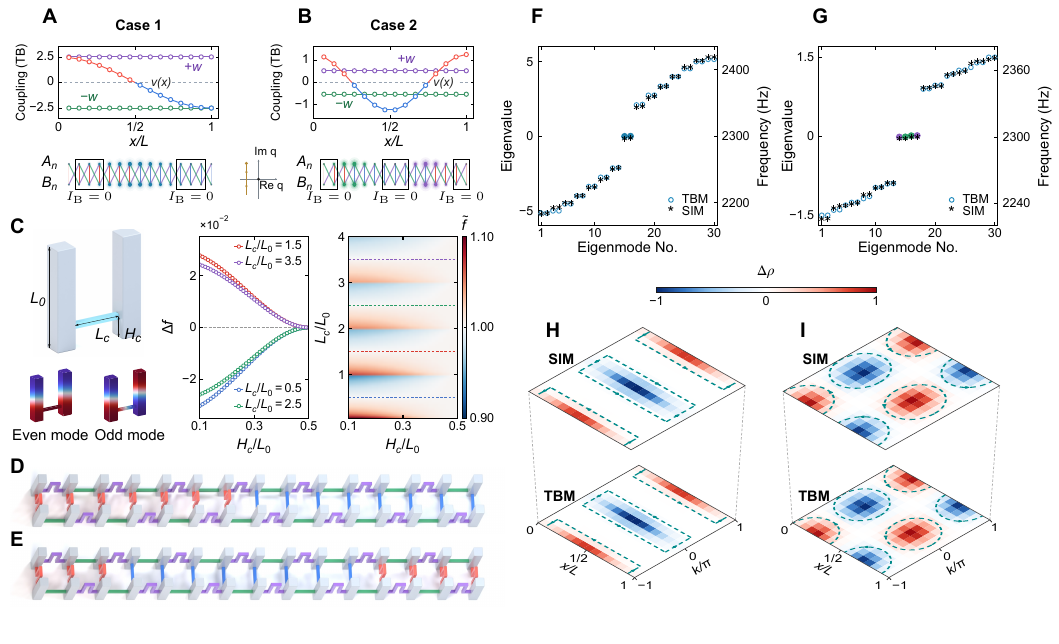}
\caption{\textbf{Design of coupling-textured acoustic chains and phase-space chiral modes.} (\textbf{A,B}) Tight-binding coupling profiles and near-zero mode intensities for Cases~1 and~2, respectively. $A_n$ and $B_n$ denote the two sites in cell $n$ at $x_n/L=n/15$. The zeros of $v(x)$ lie at $x/L=1/2$ (Case~1) and $x/L=1/4$ and $3/4$ (Case~2). Red and blue bonds denote positive and negative intracell couplings $v(x)$, while purple and green bonds denote intercell couplings $+w$ and $-w$. Circle size and shading encode mode intensity. In \textbf{B}, green and purple distinguish the two mode pairs. Boxes mark gapped regions with $I_{\mathrm B}=0$, and the inset shows the trajectory of $q$ in the complex plane. (\textbf{C}) Two-cavity calibration. The normalized even--odd frequency splitting $\Delta f$ measures the signed coupling (middle), and the normalized mean frequency $\widetilde{f}$ tracks the resonance centre (right). (\textbf{D,E}) Fifteen-unit-cell acoustic chains for Case~1 (\textbf{D}) and Case~2 (\textbf{E}). (\textbf{F,G}) Tight-binding eigenvalues (TBM, circles, left) and full-wave eigenfrequencies (SIM, asterisks, right) showing two (\textbf{F}) and four (\textbf{G}) near-zero modes. (\textbf{H}) Phase-space chiral densities $\Delta\rho$ for Case~1 from TBM (lower) and SIM at 2297~Hz (upper), with wavepacket width $\sigma_{\rm p}=2.19$~cells. (\textbf{I}) Corresponding maps for Case~2 from TBM (lower) and SIM at 2299~Hz (upper), with $\sigma_{\rm p}=1.00$~cell. Both panels share a common colour scale. Dashed contours mark the shells (Supplementary Note~3).}
\label{fig:fig2}
\end{figure}

Despite the vanishing conventional invariants, the tight-binding spectra host two near-zero modes in Case~1 and four in Case~2, matching the full-wave acoustic eigenmodes centered at 2296.8 and 2299.3~Hz (Fig.~\ref{fig:fig2}F,G). These modes overlap in real space near $x_0=L/2$ in Case~1 and in pairs near $x_1=L/4$ and $x_2=3L/4$ in Case~2 (Fig.~\ref{fig:fig2}A,B), requiring phase-space and chirality resolution to separate them. Because $H$ obeys chiral symmetry $\{H,\Gamma\}=0$ with $\Gamma=\mathrm{diag}(+1,-1)$ in the $(A,B)$ sublattice basis~\cite{Chiu2016}, sublattices $A$ and $B$ carry chiralities $+1$ and $-1$, respectively. As finite-size hybridization mixes opposite chiralities within individual eigenstates, we form the equal-weight projector $P_0=\sum_{m\in\mathcal{M}_0}|\psi^{(m)}\rangle\langle\psi^{(m)}|$ onto the near-zero subspace $\mathcal{M}_0$. Probing $P_0$ with sublattice Gaussian wavepackets $|g^{\alpha}_{x,k}\rangle$ ($\alpha=A,B$) centered at $(x,k)$ yields the phase-space chiral density $\Delta\rho(x,k)=\langle g^{A}_{x,k}|P_0|g^{A}_{x,k}\rangle-\langle g^{B}_{x,k}|P_0|g^{B}_{x,k}\rangle$~\cite{Hillery1984,Husimi1940} (Supplementary Note~3). With the packet width matched to the local zero-mode size, $\Delta\rho>0$ and $\Delta\rho<0$ mark regions dominated by sublattices $A$ and $B$, respectively.

The tight-binding maps of $\Delta\rho$ (Fig.~\ref{fig:fig2}H,I, lower planes) separate the spatially overlapping modes into distinct momentum sectors around $k=0$ and $k=\pi$. In Case~1, $\Delta\rho$ is negative near $(x_0,0)$ and positive near $(x_0,\pi)$, indicating $B$- and $A$-sublattice dominance, respectively. Case~2 shows the same $B$ and $A$ dominance near $x_1$ and reverses it to $A$ and $B$ near $x_2$, yielding chiralities $(-1,+1,+1,-1)$ ordered by position and then momentum. Reconstructing $P_0$ from the complete simulated response matrices at 2297 and 2299~Hz reproduces these sectors (Fig.~\ref{fig:fig2}H,I, upper planes, and Supplementary Note~3).

To characterize these sectors topologically, we enclose each gapless point $(x_j,k_\ell)$ ($k_\ell=0,\pi$) with a counterclockwise gapped shell $\Sigma$ on which $q(x,k)\neq0$ (Fig.~\ref{fig:fig2}H,I, dashed curves)~\cite{JezequelDelplace2024,JezequelMora2026}. In the semiclassical limit, where $q(x,k)$ varies slowly along $\Sigma$ relative to the local gap $|q|$~\cite{JezequelDelplace2024}, the shell invariant reduces to the winding number
\begin{equation}
\IS^{\Sigma}=\frac{1}{2\pi\ii}\oint_{\Sigma}q^{-1}(x,k)\,\dd q(x,k),
\label{eq:shell_winding}
\end{equation}
which is invariant under smooth gapped deformations of $\Sigma$. Evaluating Eq.~\eqref{eq:shell_winding} yields $\IS^{\Sigma}=-1$ and $+1$ around $(x_0,0)$ and $(x_0,\pi)$ in Case~1, and $-1,+1,+1,-1$ around $(x_1,0)$, $(x_1,\pi)$, $(x_2,0)$ and $(x_2,\pi)$ in Case~2 (Supplementary Note~1). The mode--shell correspondence equates each shell winding to the mode index, the signed number of enclosed zero modes~\cite{JezequelDelplace2024},
\begin{equation}
\IM^{\Sigma}=N_+^{\Sigma}-N_-^{\Sigma}=\IS^{\Sigma},
\label{eq:correspondence}
\end{equation}
where $N_+^{\Sigma}$ and $N_-^{\Sigma}$ count enclosed zero modes of chirality $+1$ and $-1$, respectively. Analytically, linearizing $q(x,k)$ around each gapless point yields a single normalizable zero mode on sublattice $A$ for $\IS^{\Sigma}=+1$ and on sublattice $B$ for $\IS^{\Sigma}=-1$, accounting for the sublattice dominance in Fig.~\ref{fig:fig2}H,I~{\renewcommand{\citeright}{; Supplementary Note~1)}\cite{JackiwRebbi1976,JezequelDelplace2024}}.

Quantitatively, the operator mode index~\cite{JezequelDelplace2024} inside each displayed shell $\Sigma$ is evaluated as $\tilde{I}_{\rm M}^{\Sigma}=\operatorname{Tr}(\Gamma P_0\Theta_{\Sigma})=N_k^{-1}\sum_{(x,k)\in\Omega_{\Sigma}}\Delta\rho(x,k)$, where $0\le\Theta_{\Sigma}\le I$ is the wavepacket cutoff operator on the enclosed region $\Omega_{\Sigma}$ and $N_k$ is the number of momentum grid points (Supplementary Notes~3 and~6). For the $N=15$ tight-binding chains, we obtain $\tilde{I}_{\rm M}^{\Sigma}=-0.945$ and $+0.945$ in Case~1, and $-0.806$, $+0.806$, $+0.807$ and $-0.807$ in Case~2. Because finite wavepacket windows measure signed modal weights rather than exact integer counts, their magnitudes remain below unity. Jointly scaling the coupling texture, spatial window and matched wavepacket width from $N=15$ to 120 drives $\tilde{I}_{\rm M}^{\Sigma}$ exponentially toward $\pm1$, matching $\IS^{\Sigma}$ on every shell (Supplementary Fig.~S8). At each coupling zero, the opposite chiralities of the $k=0$ and $k=\pi$ sectors cancel in real space, so that invariants counting only the net chirality vanish, whereas local phase-space shells resolve each chiral mode.

\subsection*{Observation of the mode--shell correspondence}

To observe the mode--shell correspondence experimentally, we fabricate both 15-unit-cell acoustic chains by 3D printing (Fig.~\ref{fig:fig3}A,B). We sequentially excite all 30 cavities and measure the complex acoustic pressure at every site, aligning the spectra from different sources with zero-mean frequency shifts determined by acoustic reciprocity (Materials and Methods; Supplementary Note~2). The peaks in the response power projected onto the simulated near-zero modes occur at 2282.7 and 2283.3~Hz for Cases~1 and~2, corresponding to the simulated peaks at 2297 and 2299~Hz (Supplementary Note~3 and Fig.~S1). At these frequencies, the experimental chiral density $\Delta\rho$ reconstructed from the calibrated response matrix resolves all spatially overlapping near-zero sectors (Fig.~\ref{fig:fig3}C,G). Case~1 shows $B$- and $A$-sublattice dominance near $(x_0,0)$ and $(x_0,\pi)$, respectively, whereas Case~2 displays the same $B$ and $A$ dominance near $x_1$ and reverses it to $A$ and $B$ near $x_2$, reproducing the tight-binding and full-wave predictions.

To extract quantitative shell and mode indices, we calibrate relative complex source-coupling factors via acoustic reciprocity to obtain the complete $30\times30$ response matrix $\widehat{G}(f)$ (Fig.~\ref{fig:fig3}D,H; Supplementary Note~2). Near cavity resonance, onsite detuning and uniform loss reside in the diagonal sublattice blocks of $-\widehat{G}^{-1}(f)$, whereas its off-diagonal blocks capture the intersublattice couplings of $H$~\cite{Ma2017Tomography}. Applying the discrete Wigner--Weyl transform~\cite{JezequelDelplace2024} to $-\widehat{G}^{-1}(f)$ yields the phase-space chiral block
\begin{equation}
q_G(n,k;f)=-\sum_r h_{\sigma_{\rm d}}(r)\,\bigl[\widehat{G}^{-1}(f)\bigr]_{B,n+r;A,n}\,e^{-\mathrm{i}kr},
\label{eq:green_symbol}
\end{equation}
summed over all in-sample cell displacements $r$, with the window $h_{\sigma_{\rm d}}(r)=\exp[-r^2/(2\sigma_{\rm d}^2)]$ (\mbox{$\sigma_{\rm d}=2$~cells}) in experiment to suppress long-range noise and $h_{\sigma_{\rm d}}(r)=1$ in simulation (Supplementary Note~2). After spatial interpolation, $\arg q_G(x,k;f)$ exhibits two vortices of opposite circulation near $(x_0,0)$ and $(x_0,\pi)$ in Case~1, and two such pairs in Case~2, reversed in circulation between $x_1$ and $x_2$ (Fig.~\ref{fig:fig3}E,I). Along each counterclockwise gapped shell $\Sigma$ where $q_G\neq0$, the shell winding
\begin{equation}
\IS^{\Sigma}=\frac{1}{2\pi}\oint_\Sigma\dd\arg q_G(x,k;f)
\label{eq:measured_winding}
\end{equation}
evaluates to $-1$ and $+1$ in Case~1, and $-1$, $+1$, $+1$ and $-1$ in Case~2 in both experiment and simulation (Fig.~\ref{fig:fig3}F,J). Shells enclosing no mode give zero winding, and expanding a shell to enclose two opposite-chirality sectors likewise yields zero net winding, confirming that shell windings are additive (Supplementary Fig.~S2).

From the off-diagonal blocks of $-\widehat{G}^{-1}(f)$, we likewise construct an effective chiral-symmetric operator $H_{\rm ch}$ via global phase alignment and Hermitianization, and form from its two or four near-zero eigenstates the equal-weight projector $P_0$ used in Fig.~\ref{fig:fig3}C,G (Supplementary Note~3). The number of these near-zero states is read from the spectrum reconstructed from the measured response rather than imposed, as two (Case~1) and four (Case~2) eigenvalues are more than a factor of 30 smaller in magnitude than the rest, and each shell captures a single dominant state (Supplementary Fig.~S3c,d). Inside the displayed shells $\Sigma$, the experimental mode traces $\tilde{I}_{\rm M}^{\Sigma}$ give $-0.911$ and $+0.908$ in Case~1, and $-0.762$, $+0.758$, $+0.737$ and $-0.726$ in Case~2, in close agreement with full-wave simulations and tight-binding predictions (Supplementary Note~3). These modal weights remain stable across the mid-gap drive-frequency window, invariant under spectral cutoffs between the near-zero cluster and the bulk spectrum (Supplementary Note~3 and Fig.~S3), and consistent with the sign of $\IS^{\Sigma}$ on every shell. Summed over position at fixed momentum, or over momentum at fixed position, the four Case~2 traces cancel to within 0.04, so that summing over either coordinate obscures the individual charges. The shell windings and mode traces derive from the same measured response matrix, but their agreement is not automatic, since each winding samples only the gapped shell and each trace measures the chiral weight of near-zero states inside it. Interpolating between the phase-aligned symbols of the inverse response and $H_{\rm ch}$ preserves all six shell windings (Supplementary Note~6). Together with the quantized shell windings and isolated near-zero clusters, these measurements are consistent with the mode--shell correspondence in all six sectors, as further supported by finite-size convergence, real-space controls and perturbation analyses (Supplementary Note~6, Fig.~S8 and Table~S1).

Furthermore, we demonstrate selective excitation of phase-space modes by controlling the position and momentum of a Gaussian source. We coherently synthesize the projected fields \mbox{$\mathbf{p}_0=P_0\widehat{G}\mathbf{w}$} from the calibrated response matrix using Gaussian source-weight vectors $\mathbf{w}$ (Supplementary Note~3). In Case~1, varying the input momentum from $\pi$ to $0$ at the same position switches the dominant sublattice from $A$ to $B$, with contrasts of 33.5 and 33.7~dB, respectively (Fig.~\ref{fig:fig3}K,M). An input at the intervening gapped momentum $\pi/2$ yields only 1.21\% of the projected field norm for $\pi$ (Fig.~\ref{fig:fig3}L and Supplementary Fig.~S4). Conversely, in Case~2, shifting the source from $x_1$ to $x_2$ at fixed momentum reverses the dominant sublattice, with contrasts ranging from 15.3 to 21.3~dB (Supplementary Fig.~S5m--p). These results demonstrate that position and momentum jointly select modes of definite chirality, consistent with the enclosed phase-space charges. The same sublattice preferences persist without projection (Supplementary Note~3).

\subsection*{Extension to four-dimensional phase space}

We next extend this design to a two-dimensional chiral-symmetric lattice with four sites per unit cell, grouped into opposite-chirality sublattice pairs $A=(A_1,A_2)$ and $B=(B_1,B_2)$ (Supplementary Note~4). Its local phase-space chiral block takes the $2\times2$ form
\begin{equation}
q_{2\mathrm D}=\begin{pmatrix}q_x^+&-q_y^-\\q_y^+&q_x^-\end{pmatrix},
\qquad q_\mu^\pm=v_\mu\pm2\ii w_\mu\sin\kappa_\mu,
\label{eq:2d_block}
\end{equation}
where $\mu=x,y$ and $\kappa_\mu=k_\mu a_c$ is the dimensionless momentum for unit-cell spacing $a_c$ (with $a_c=1$ in Fig.~\ref{fig:fig4}C,E). The intercell couplings have uniform magnitude $w_x=w_y=w>0$, whereas the intracell couplings $v_x(x)=2w\cos(\pi x/L)$ and $v_y(y)=2w\cos(\pi y/L)$ across sample length $L$ vanish simultaneously at $(x_0,y_0)=(L/2,L/2)$. Because $\det q_{2\mathrm D}=v_x^2+v_y^2+4w^2(\sin^2\kappa_x+\sin^2\kappa_y)$, the local spectrum closes at four isolated phase-space zeros sharing $(x_0,y_0)$ at distinct momenta $(\kappa_x,\kappa_y)=(0,0)$, $(\pi,0)$, $(0,\pi)$ and $(\pi,\pi)$. We implement this model in a 3D-printed acoustic lattice of $5\times5$ unit cells (Fig.~\ref{fig:fig4}A), for which full-wave simulations reveal a cluster of four near-zero eigenmodes (Fig.~\ref{fig:fig4}B) and provide the shell invariants, whose real- and momentum-space signatures we verify experimentally.

In four-dimensional phase space, each isolated zero is enclosed by a three-dimensional spherical shell $S^3$, illustrated in Fig.~\ref{fig:fig4}C by its two-dimensional section $S^2$ at $y=y_0$. Because $q_{2\mathrm D}$ is a $2\times2$ matrix, Eq.~\eqref{eq:shell_winding} generalizes on a gapped shell to the three-dimensional winding number of its unitary polar flattening $Q=q_{2\mathrm D}(q_{2\mathrm D}^\dagger q_{2\mathrm D})^{-1/2}$~{\renewcommand{\citeright}{; Supplementary Notes~4 and~5)}\cite{JezequelDelplace2024,JezequelDelplace2025,Ryu2010Tenfold}}. Acquiring a reciprocity-calibrated $100\times100$ response matrix experimentally would require $10^4$ sequential source--receiver measurements susceptible to cumulative ambient drift. We therefore evaluate the $S^3$ shell invariants from the complete simulated response matrix $G$ at the four-mode projected-power maximum (2318~Hz). Inverting $G$ in full and applying the discrete Wigner--Weyl transform $q_G=-[(G^{-1})_W]_{BA}$ yields three-dimensional shell windings $\IS^{\Sigma}$ of $+0.998$, $-0.998$, $-0.998$ and $+0.998$ at $(0,0)$, $(\pi,0)$, $(0,\pi)$ and $(\pi,\pi)$, which converge to $\pm1.000$ under grid refinement, whereas control shells centered at $(0,\pi/2)$ and $(\pi,\pi/2)$ give $0.000$ at the displayed precision (Fig.~\ref{fig:fig4}C; Supplementary Note~5). Although the four charges sum to zero, each shell predicts a localized mode of matching chirality.

{\widowpenalty=10000 On the mode side, constructing $H_{\rm ch}$ and its four-state near-zero projector $P_0$ from the off-diagonal blocks of $-G^{-1}$ yields four-dimensional quadrant modal weights matching the shell-winding signs $(+1,-1,-1,+1)$ with magnitudes of $0.848$ to $0.862$, consistent with the finite-size $5\times5$ tight-binding value of $0.884$ and invariant to spectral cutoffs between the near-zero cluster and the bulk spectrum (Supplementary Note~5). In the same full-wave model, varying the input momentum of a Gaussian source at $(x_0,y_0)$ selectively excites the four sectors in the same $A,B,B,A$ chirality order (Supplementary Fig.~S7). Experimentally, we directly probe these modes by driving each central-cell cavity at the measured four-mode projected-power maximum of 2304.1~Hz (2318~Hz in simulation) and mapping the normalized same-chirality intensities $\widetilde I_A$ and $\widetilde I_B$ in real and momentum space (Supplementary Note~4 and Fig.~S6). Both $\widetilde I_A$ and $\widetilde I_B$ localize around the central coupling zero in real space (Fig.~\ref{fig:fig4}D), whereas in momentum space $\widetilde I_A$ peaks at the zone center and the outermost sampled diagonal momenta and $\widetilde I_B$ concentrates toward the $k_x$ and $k_y$ zone edges (Fig.~\ref{fig:fig4}E). These distributions remain stable around the peak frequency and closely reproduce simulations (cosine similarities of $0.9605$ in real space and $0.9865$ in momentum space; Supplementary Note~4). The observed intensity asymmetries may reflect fabrication tolerances and acoustic loss. Together with the simulated $S^3$ shell windings $(+1,-1,-1,+1)$, these results confirm that four modes of opposite chiralities coexist at one real-space point while remaining separated and topologically distinct in four-dimensional phase space.\par}

\subsection*{Discussion}

The phase space explored here differs fundamentally from real space, momentum space and synthetic dimensions in that its coordinates do not commute~\cite{Moyal1949,OzawaPrice2019Synthetic}. The uncertainty principle therefore assigns each topological mode a minimum phase-space volume, the Planck cell, which the texture gradient can squeeze in position or in momentum while the shell winding remains unchanged~{\renewcommand{\citeright}{; Supplementary Note~1)}\cite{JezequelDelplace2024,Husimi1940}}. Within the smooth-texture, symmetry-preserving regime, where adjacent cells remain separated~{\renewcommand{\citeright}{; Supplementary Note~6)}\cite{JezequelDelplace2024}}, several protected modes can be stacked in momentum at the same position, as demonstrated here, and may serve as independent channels within a shared spatial footprint. In non-Hermitian lattices, moreover, the left and right eigenvectors of the same mode can occupy different cells~\cite{Kunst2018Biorthogonal}, which would decouple optimal excitation from optimal detection. Topological design thus extends from positioning modes in real space to shaping and stacking them in phase space.

Furthermore, phase space has twice the dimension of its lattice, so that two- and three-dimensional lattices possess four- and six-dimensional phase spaces and thereby provide a direct platform for higher-dimensional topology~\cite{JezequelDelplace2025}. Beyond the point-like modes observed here, the mode--shell correspondence predicts unidirectional, Dirac and Weyl modes that extend along lines, surfaces and three-dimensional manifolds of phase space, respectively, each linked by a gapped shell~\cite{JezequelDelplace2024,JezequelDelplace2025}. Such shells include spheres and tori of up to five dimensions, whose invariants range from the winding numbers studied here to higher winding numbers and the first and second Chern numbers~\cite{JezequelDelplace2025,Ryu2010Tenfold}. Valley kink modes represent one class of this hierarchy, namely unidirectional modes at a few fixed momenta~\cite{Lu2017Valley,JezequelDelplace2025}. Phase-space topology thus extends well beyond valley topology, and predicts in experimentally accessible lattices a far richer family of topological modes, from fully localized to propagating, protected by higher-dimensional invariants.

Phase space also admits symmetries that mix position and momentum and thus have no purely real-space counterpart, the most elementary being the quarter turn that exchanges the two up to a sign~\cite{Lohmann1993}. In the four-dimensional phase space of a two-dimensional lattice with a periodic texture, symplectic transformations further permit symmetries of order five, eight and twelve~\cite{Burgisser1982}, all of which are forbidden in periodic crystals of two and three dimensions. Lattices with suitably designed textures and couplings may realize these symmetries and host topological modes protected by them, thereby extending topological classification beyond real-space crystallography.
\par\begin{samepage}
More generally, any pair of conjugate variables defines a phase space, including angle and angular momentum~\cite{CarruthersNieto1968} as well as time and frequency. Topological studies of time-varying media have so far combined time with position or momentum, with which it commutes~\cite{Lustig2018,Ren2025,Feis2025,Xiong2025,Tong2025,LiMW2025}. Time--frequency phase space, by contrast, has noncommuting coordinates and must obey causality, as no response precedes its excitation~\cite{Feis2025}. Causality may thus restrict the shell invariants and distinguish the two chiralities, one emitting a fixed pulse and the other selecting a single incoming waveform, which points toward an intrinsically causal mode--shell correspondence. Topological physics has to date been developed separately in real space and in momentum space, and the phase space of conjugate variables now provides a broader setting for both.
\par\end{samepage}
\clearpage

\clearpage

\clearpage

\begin{figure}[p]
\centering
\includegraphics[width=1\textwidth]{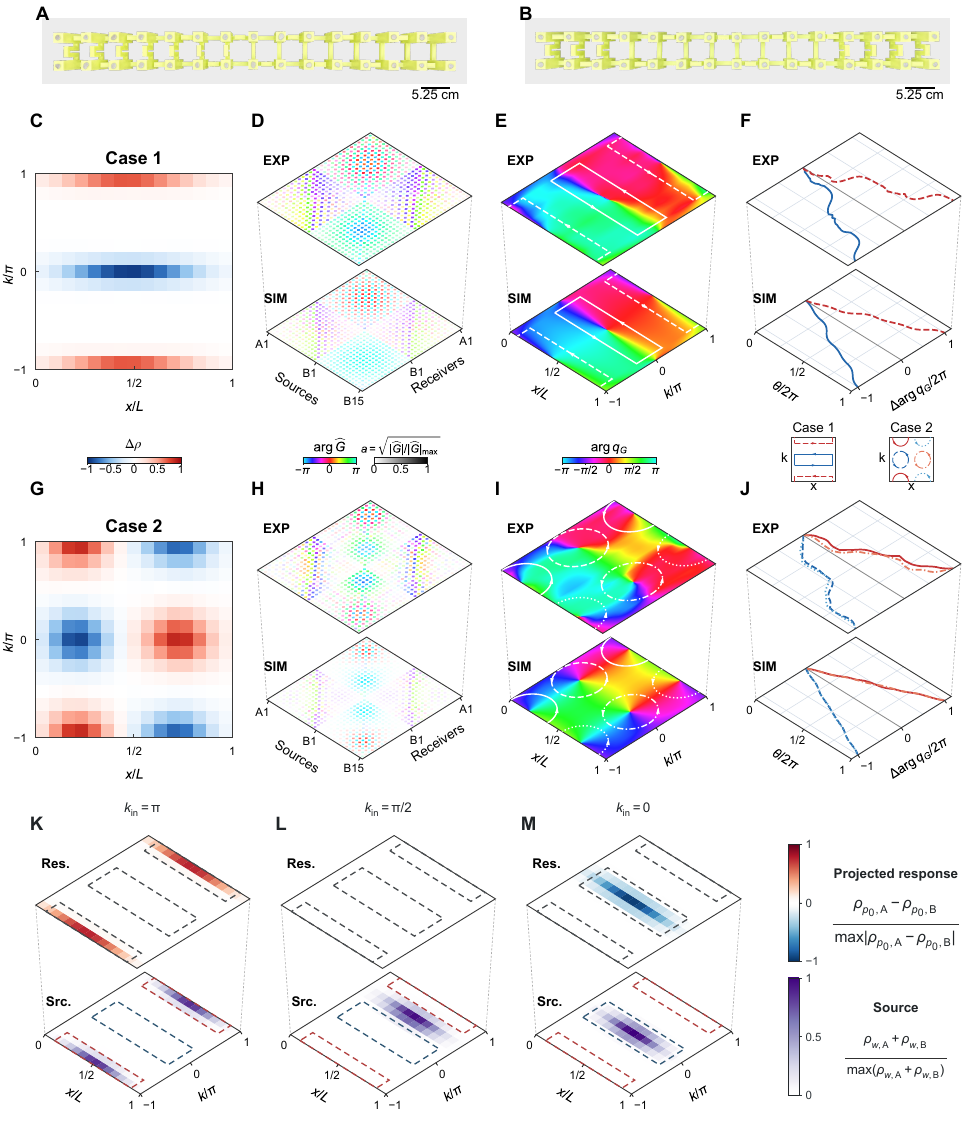}
\caption{\textbf{Experimental observation of phase-space modes, shell windings and selective excitation.} (\textbf{A,B}) Fabricated 15-unit-cell acoustic chains for Cases~1 and~2 (scale bars, 5.25~cm).}
\label{fig:fig3}
\end{figure}
\clearpage

\noindent\textbf{Figure~\ref{fig:fig3} (continued).} (\textbf{C--J}) Results for Case~1 (\textbf{C--F}) and Case~2 (\textbf{G--J}) at 2282.7 and 2283.3~Hz in experiment (EXP) and 2297 and 2299~Hz in simulation (SIM), respectively. Upper and lower planes in \textbf{D--F} and \textbf{H--J} show EXP and SIM, respectively. (\textbf{C,G}) Experimental chiral densities $\Delta\rho$ reconstructed from calibrated response matrices and shown on a common colour scale. (\textbf{D,H}) Reciprocity-calibrated $30\times30$ response matrices $\widehat{G}$, ordered as $A_1,\ldots,A_{15},B_1,\ldots,B_{15}$, where hue encodes $\arg\widehat{G}$ and colour intensity encodes $a=\sqrt{|\widehat{G}|/|\widehat{G}|_{\max}}$. (\textbf{E,I}) Phase $\arg q_G(x,k)$ reconstructed from $-\widehat{G}^{-1}$ (Supplementary Note~2), with white contours tracing counterclockwise shells $\Sigma$. (\textbf{F,J}) Shell phase accumulation $\Delta\arg q_G/(2\pi)$ versus $\theta/(2\pi)$, yielding windings $+1$ (red, $A$-dominated) and $-1$ (blue, $B$-dominated). (\textbf{K--M}) Selective excitation of phase-space modes in Case~1 at 2282.7~Hz. Lower planes show Gaussian sources (Src.) centred at cell $n=8$ (the midpoint of the plotted axis) with width $\sigma_{\rm s}=1.8$~cells and input momenta $k_{\mathrm{in}}=\pi$ (\textbf{K}), $\pi/2$ (\textbf{L}) and $0$ (\textbf{M}). Upper planes show the experimental field projected onto the two near-zero modes, $\boldsymbol p_0=P_0\widehat G\boldsymbol w$ (Res.). Purple encodes the source density $\rho_{w,A}+\rho_{w,B}$. Red and blue indicate $A$ and $B$ dominance in the projected response $\rho_{p_0,A}-\rho_{p_0,B}$, respectively. Each quantity is divided by its own maximum absolute value across the three inputs. Dashed rectangles mark the $k=0$ and $k=\pi$ shells (Supplementary Note~3).
\clearpage

\begin{figure}[p]
\centering
\includegraphics[width=0.87\textwidth]{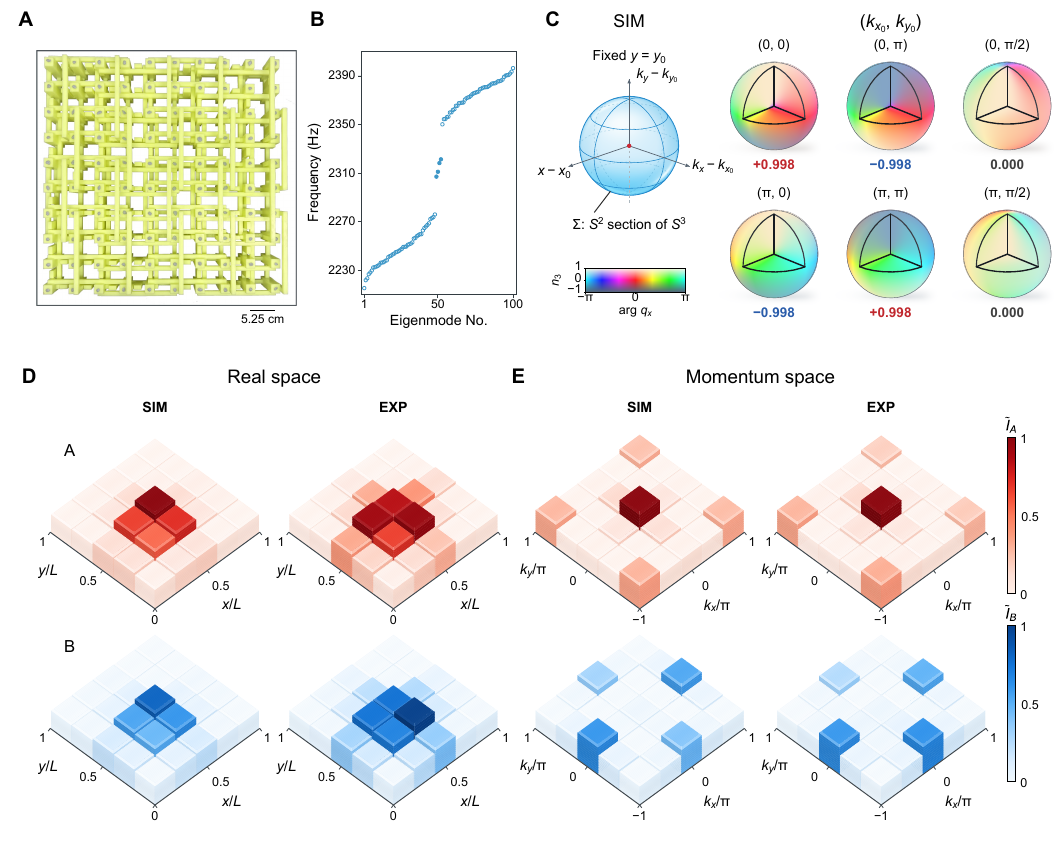}
\caption{\textbf{Phase-space localization and shell topology in a two-dimensional acoustic lattice.} (\textbf{A}) Fabricated $5\times5$-unit-cell lattice with four cavities per cell (scale bar, 5.25~cm). (\textbf{B}) Full-wave eigenfrequency spectrum with four near-zero modes (filled circles). (\textbf{C}) The schematic on the left illustrates an $S^2$ section of an $S^3$ shell at $y=y_0$. The six sections on the right are reconstructed from the simulated $100\times100$ response matrix at 2318~Hz, including two controls centred at $(0,\pi/2)$ and $(\pi,\pi/2)$. Each section is labelled by its momentum centre $(k_{x_0},k_{y_0})$ and the winding number evaluated over the full $S^3$ shell. Hue encodes $\arg q_x$, while blue-grey and warm white correspond to $n_3=-1$ and $+1$, respectively (Supplementary Note~5). (\textbf{D}) Normalized real-space intensities $\widetilde{I}_A$ (red) and $\widetilde{I}_B$ (blue) under central-cell driving in SIM at 2318~Hz (left) and EXP at 2304.1~Hz (right). The coupling zero at $(x_0,y_0)=(L/2,L/2)$ lies between cells 2 and 3 on each axis, at $(0.4,0.4)$ on the plotted grid. (\textbf{E}) Corresponding normalized momentum-space intensities obtained from the native $5\times5$ FFT, with the same colour and panel conventions as in \textbf{D}. Heights in \textbf{D} and \textbf{E} are normalized to the joint maximum of the $A$ and $B$ intensities separately for each dataset and domain (Supplementary Note~4).}
\label{fig:fig4}
\end{figure}

\section*{Acknowledgments}
We thank Tao Xiao for assistance with experimental data acquisition.

\noindent We used OpenAI Codex to assist with programming, data analysis and figure formatting, as detailed in the Materials and Methods, and Claude (Anthropic) to assist with drafting and editing parts of the text. The authors reviewed all outputs and take full responsibility for the content.

\paragraph*{Funding:}
B. X. acknowledges funding from the National Key R\&D Program of China (Grant Nos. 2025YFA1412300 and 2023YFA1407700), the National Natural Science Foundation of China (Grant Nos. 62475225 and 12404187), the Shenzhen Science and Technology Innovation Commission (Grant No. JCYJ20240813113619025), and the Guangdong Provincial Quantum Science Strategic Initiative (Grant No. GDZX2604007).

\paragraph*{Author contributions:}
B.~X. conceived the idea and guided the research. B.~X. and W.~Z. developed the theoretical analysis. W.~Z. performed the numerical simulations, conducted the experiments, and analysed the data. B.~X. and W.~Z. wrote the manuscript and Supplementary Materials.

\newpage
\paragraph*{Competing interests:}
The authors declare no competing interests.
\paragraph*{Data, code, and materials availability:}
Data S1 provides the numerical data underlying the figures. The supplementary materials describe sample fabrication. The raw acoustic spectra, simulation outputs, processed data, lattice geometry scripts and analysis code will be made publicly available on Zenodo upon publication~\cite{ZhangXieZenodo}.

\subsection*{Supplementary materials}
Materials and Methods\\
Supplementary Text (Notes 1 to 6)\\
Figs. S1 to S8\\
Table S1\\
Data S1 (tabulated figure data, \mbox{\texttt{Data\_S1.xlsx}})


\clearpage

\begin{thebibliography}{99}
\bibitem{SSH1979} W.~P.~Su, J.~R.~Schrieffer, A.~J.~Heeger, Solitons in polyacetylene. \emph{Phys. Rev. Lett.} \textbf{42}, 1698--1701 (1979).

\bibitem{Haldane1988} F.~D.~M.~Haldane, Model for a quantum Hall effect without Landau levels: Condensed-matter realization of the `parity anomaly'. \emph{Phys. Rev. Lett.} \textbf{61}, 2015--2018 (1988).

\bibitem{HasanKane2010} M.~Z.~Hasan, C.~L.~Kane, Colloquium: Topological insulators. \emph{Rev. Mod. Phys.} \textbf{82}, 3045--3067 (2010).

\bibitem{QiZhang2011} X.-L.~Qi, S.-C.~Zhang, Topological insulators and superconductors. \emph{Rev. Mod. Phys.} \textbf{83}, 1057--1110 (2011).

\bibitem{TKNN1982} D.~J.~Thouless, M.~Kohmoto, M.~P.~Nightingale, M.~den~Nijs, Quantized Hall conductance in a two-dimensional periodic potential. \emph{Phys. Rev. Lett.} \textbf{49}, 405--408 (1982).

\bibitem{Hatsugai1993} Y.~Hatsugai, Chern number and edge states in the integer quantum Hall effect. \emph{Phys. Rev. Lett.} \textbf{71}, 3697--3700 (1993).

\bibitem{JackiwRebbi1976} R.~Jackiw, C.~Rebbi, Solitons with fermion number 1/2. \emph{Phys. Rev. D} \textbf{13}, 3398--3409 (1976).

\bibitem{Delplace2017Equatorial} P.~Delplace, J.~B.~Marston, A.~Venaille, Topological origin of equatorial waves. \emph{Science} \textbf{358}, 1075--1077 (2017).

\bibitem{KaneLubensky2014} C.~L.~Kane, T.~C.~Lubensky, Topological boundary modes in isostatic lattices. \emph{Nat. Phys.} \textbf{10}, 39--45 (2014).

\bibitem{Wang2009Photon} Z.~Wang, Y.~Chong, J.~D.~Joannopoulos, M.~Solja\v{c}i\'{c}, Observation of unidirectional backscattering-immune topological electromagnetic states. \emph{Nature} \textbf{461}, 772--775 (2009).

\bibitem{Rechtsman2013} M.~C.~Rechtsman, J.~M.~Zeuner, Y.~Plotnik, Y.~Lumer, D.~Podolsky, F.~Dreisow, S.~Nolte, M.~Segev, A.~Szameit, Photonic Floquet topological insulators. \emph{Nature} \textbf{496}, 196--200 (2013).

\bibitem{Yang2015Acoustics} Z.~Yang, F.~Gao, X.~Shi, X.~Lin, Z.~Gao, Y.~Chong, B.~Zhang, Topological acoustics. \emph{Phys. Rev. Lett.} \textbf{114}, 114301 (2015).

\bibitem{He2016AcousticTI} C.~He, X.~Ni, H.~Ge, X.-C.~Sun, Y.-B.~Chen, M.-H.~Lu, X.-P.~Liu, Y.-F.~Chen, Acoustic topological insulator and robust one-way sound transport. \emph{Nat. Phys.} \textbf{12}, 1124--1129 (2016).

\bibitem{Lu2017Valley} J.~Lu, C.~Qiu, L.~Ye, X.~Fan, M.~Ke, F.~Zhang, Z.~Liu, Observation of topological valley transport of sound in sonic crystals. \emph{Nat. Phys.} \textbf{13}, 369--374 (2017).

\bibitem{HaldaneRaghu2008} F.~D.~M.~Haldane, S.~Raghu, Possible realization of directional optical waveguides in photonic crystals with broken time-reversal symmetry. \emph{Phys. Rev. Lett.} \textbf{100}, 013904 (2008).

\bibitem{Lu2014Photonics} L.~Lu, J.~D.~Joannopoulos, M.~Solja\v{c}i\'{c}, Topological photonics. \emph{Nat. Photon.} \textbf{8}, 821--829 (2014).

\bibitem{Ozawa2019} T.~Ozawa, H.~M.~Price, A.~Amo, N.~Goldman, M.~Hafezi, L.~Lu, M.~C.~Rechtsman, D.~Schuster, J.~Simon, O.~Zilberberg, I.~Carusotto, Topological photonics. \emph{Rev. Mod. Phys.} \textbf{91}, 015006 (2019).

\bibitem{Ma2019Acoustics} G.~Ma, M.~Xiao, C.~T.~Chan, Topological phases in acoustic and mechanical systems. \emph{Nat. Rev. Phys.} \textbf{1}, 281--294 (2019).

\bibitem{Qi2020AcousticQuadrupole} Y.~Qi, C.~Qiu, M.~Xiao, H.~He, M.~Ke, Z.~Liu, Acoustic realization of quadrupole topological insulators. \emph{Phys. Rev. Lett.} \textbf{124}, 206601 (2020).

\bibitem{Xue2019Kagome} H.~Xue, Y.~Yang, F.~Gao, Y.~Chong, B.~Zhang, Acoustic higher-order topological insulator on a kagome lattice. \emph{Nat. Mater.} \textbf{18}, 108--112 (2019).

\bibitem{Ni2019Chiral} X.~Ni, M.~Weiner, A.~Al\`{u}, A.~B.~Khanikaev, Observation of higher-order topological acoustic states protected by generalized chiral symmetry. \emph{Nat. Mater.} \textbf{18}, 113--120 (2019).

\bibitem{Benalcazar2017} W.~A.~Benalcazar, B.~A.~Bernevig, T.~L.~Hughes, Quantized electric multipole insulators. \emph{Science} \textbf{357}, 61--66 (2017).

\bibitem{SerraGarcia2018} M.~Serra-Garcia, V.~Peri, R.~Süsstrunk, O.~R.~Bilal, T.~Larsen, L.~G.~Villanueva, S.~D.~Huber, Observation of a phononic quadrupole topological insulator. \emph{Nature} \textbf{555}, 342--345 (2018).

\bibitem{Peterson2018} C.~W.~Peterson, W.~A.~Benalcazar, T.~L.~Hughes, G.~Bahl, A quantized microwave quadrupole insulator with topologically protected corner states. \emph{Nature} \textbf{555}, 346--350 (2018).

\bibitem{TeoKane2010} J.~C.~Y.~Teo, C.~L.~Kane, Topological defects and gapless modes in insulators and superconductors. \emph{Phys. Rev. B} \textbf{82}, 115120 (2010).

\bibitem{Liu2021} Y.~Liu, S.~Leung, F.-F.~Li, Z.-K.~Lin, X.~Tao, Y.~Poo, J.-H.~Jiang, Bulk--disclination correspondence in topological crystalline insulators. \emph{Nature} \textbf{589}, 381--385 (2021).

\bibitem{Zhang2025} R.-Y.~Zhang, X.~Cui, Y.-S.~Zeng, J.~Chen, W.~Liu, M.~Wang, D.~Wang, Z.-Q.~Zhang, N.~Wang, G.-B.~Wu, C.~T.~Chan, Bulk--spatiotemporal vortex correspondence in gyromagnetic zero-index media. \emph{Nature} \textbf{641}, 1142--1148 (2025).

\bibitem{Lustig2018} E.~Lustig, Y.~Sharabi, M.~Segev, Topological aspects of photonic time crystals. \emph{Optica} \textbf{5}, 1390--1395 (2018).

\bibitem{Ren2025} Y.~Ren, K.~Ye, Q.~Chen, F.~Chen, L.~Zhang, Y.~Pan, W.~Li, X.~Li, L.~Zhang, H.~Chen, Y.~Yang, Observation of momentum-gap topology of light at temporal interfaces in a time-synthetic lattice. \emph{Nat. Commun.} \textbf{16}, 707 (2025).

\bibitem{Feis2025} J.~Feis, S.~Weidemann, T.~Sheppard, H.~M.~Price, A.~Szameit, Space-time-topological events in photonic quantum walks. \emph{Nat. Photon.} \textbf{19}, 518--525 (2025).

\bibitem{Xiong2025} J.~Xiong, X.~Zhang, L.~Duan, J.~Wang, Y.~Long, H.~Hou, L.~Yu, L.~Zou, B.~Zhang, Observation of wave amplification and temporal topological state in a non-synthetic photonic time crystal. \emph{Nat. Commun.} \textbf{16}, 11182 (2025).

\bibitem{Tong2025} S.~Tong, Q.~Zhang, G.~Li, K.~Zhang, C.~Xie, C.~Qiu, Observation of momentum-band topology in PT-symmetric Floquet lattices. \emph{Nat. Commun.} \textbf{16}, 9975 (2025).

\bibitem{LiMW2025} M.-W.~Li, J.-W.~Liu, X.~Wang, W.-J.~Chen, G.~Ma, J.-W.~Dong, Topological temporal boundary states in a non-Hermitian spatial crystal. \emph{Phys. Rev. Lett.} \textbf{135}, 187101 (2025).

\bibitem{Wigner1932} E.~Wigner, On the quantum correction for thermodynamic equilibrium. \emph{Phys. Rev.} \textbf{40}, 749--759 (1932).

\bibitem{Groenewold1946} H.~J.~Groenewold, On the principles of elementary quantum mechanics. \emph{Physica} \textbf{12}, 405--460 (1946).

\bibitem{Moyal1949} J.~E.~Moyal, Quantum mechanics as a statistical theory. \emph{Proc. Camb. Philos. Soc.} \textbf{45}, 99--124 (1949).

\bibitem{Hillery1984} M.~Hillery, R.~F.~O'Connell, M.~O.~Scully, E.~P.~Wigner, Distribution functions in physics: Fundamentals. \emph{Phys. Rep.} \textbf{106}, 121--167 (1984).

\bibitem{Lvovsky2009} A.~I.~Lvovsky, M.~G.~Raymer, Continuous-variable optical quantum-state tomography. \emph{Rev. Mod. Phys.} \textbf{81}, 299--332 (2009).

\bibitem{Atiyah1963} M.~F.~Atiyah, I.~M.~Singer, The index of elliptic operators on compact manifolds. \emph{Bull. Am. Math. Soc.} \textbf{69}, 422--433 (1963).

\bibitem{Fujikawa1979} K.~Fujikawa, Path-integral measure for gauge-invariant fermion theories. \emph{Phys. Rev. Lett.} \textbf{42}, 1195--1198 (1979).

\bibitem{Callias1978} C.~Callias, Axial anomalies and index theorems on open spaces. \emph{Commun. Math. Phys.} \textbf{62}, 213--234 (1978).

\bibitem{Kellendonk2002} J.~Kellendonk, T.~Richter, H.~Schulz-Baldes, Edge current channels and Chern numbers in the integer quantum Hall effect. \emph{Rev. Math. Phys.} \textbf{14}, 87--119 (2002).

\bibitem{JezequelDelplace2024} L.~Jezequel, P.~Delplace, Mode-shell correspondence, a unifying phase space theory in topological physics -- Part I: Chiral number of zero-modes. \emph{SciPost Phys.} \textbf{17}, 060 (2024).

\bibitem{JezequelDelplace2025} L.~Jezequel, P.~Delplace, Mode-shell correspondence, a unifying phase space theory in topological physics -- Part II: Higher-dimensional spectral invariants. \emph{SciPost Phys.} \textbf{18}, 193 (2025).

\bibitem{Martinez2026} M.~F.~Mart\'{\i}nez, L.~Jezequel, J.~H.~Bardarson, T.~Klein~Kvorning, J.~D.~Hannukainen, One-particle density matrix framework for mode-shell correspondence: Characterizing topology in amorphous higher-order topological insulators. \emph{Phys. Rev. Res.} \textbf{8}, 023320 (2026).

\bibitem{BiancoResta2011} R.~Bianco, R.~Resta, Mapping topological order in coordinate space. \emph{Phys. Rev. B} \textbf{84}, 241106(R) (2011).

\bibitem{Loring2015} T.~A.~Loring, K-theory and pseudospectra for topological insulators. \emph{Ann. Phys.} \textbf{356}, 383--416 (2015).

\bibitem{Cerjan2023Local} W.~Cheng, A.~Cerjan, S.-Y.~Chen, E.~Prodan, T.~A.~Loring, C.~Prodan, Revealing topology in metals using experimental protocols inspired by K-theory. \emph{Nat. Commun.} \textbf{14}, 3071 (2023).

\bibitem{Ryu2010Tenfold} S.~Ryu, A.~P.~Schnyder, A.~Furusaki, A.~W.~W.~Ludwig, Topological insulators and superconductors: Tenfold way and dimensional hierarchy. \emph{New J. Phys.} \textbf{12}, 065010 (2010).

\bibitem{Wang2023CouplingInverted} D.~Wang, Y.~Deng, J.~Ji, M.~Oudich, W.~A.~Benalcazar, G.~Ma, Y.~Jing, Realization of a $\mathbb Z$-classified chiral-symmetric higher-order topological insulator in a coupling-inverted acoustic crystal. \emph{Phys. Rev. Lett.} \textbf{131}, 157201 (2023).

\bibitem{Chiu2016} C.-K.~Chiu, J.~C.~Y.~Teo, A.~P.~Schnyder, S.~Ryu, Classification of topological quantum matter with symmetries. \emph{Rev. Mod. Phys.} \textbf{88}, 035005 (2016).

\bibitem{Husimi1940} K.~Husimi, Some formal properties of the density matrix. \emph{Proc. Phys. Math. Soc. Jpn.} \textbf{22}, 264--314 (1940).

\bibitem{JezequelMora2026} L.~Jezequel, C.~Mora, Spectral localizers in phase space: $\mathbb{Z}$ and $\mathbb{Z}_2$ invariants for higher-order, semimetal, and valley modes. arXiv:2611.26160 [cond-mat.mes-hall] (2026).

\bibitem{Ma2017Tomography} R.~Ma, C.~Owens, A.~LaChapelle, D.~I.~Schuster, J.~Simon, Hamiltonian tomography of photonic lattices. \emph{Phys. Rev. A} \textbf{95}, 062120 (2017).

\bibitem{OzawaPrice2019Synthetic} T.~Ozawa, H.~M.~Price, Topological quantum matter in synthetic dimensions. \emph{Nat. Rev. Phys.} \textbf{1}, 349--357 (2019).

\newpage
\bibitem{Kunst2018Biorthogonal} F.~K.~Kunst, E.~Edvardsson, J.~C.~Budich, E.~J.~Bergholtz, Biorthogonal bulk--boundary correspondence in non-Hermitian systems. \emph{Phys. Rev. Lett.} \textbf{121}, 026808 (2018).

\bibitem{Lohmann1993} A.~W.~Lohmann, Image rotation, Wigner rotation, and the fractional Fourier transform. \emph{J. Opt. Soc. Am. A} \textbf{10}, 2181--2186 (1993).

\bibitem{Burgisser1982} B.~B{\"u}rgisser, Elements of finite order in symplectic groups. \emph{Arch. Math. (Basel)} \textbf{39}, 501--509 (1982).

\bibitem{CarruthersNieto1968} P.~Carruthers, M.~M.~Nieto, Phase and angle variables in quantum mechanics. \emph{Rev. Mod. Phys.} \textbf{40}, 411--440 (1968).

\bibitem{ZhangXieZenodo} W.~Zhang, B.~Xie, Data and code for ``Observation of phase-space topology'', Zenodo (2026). \url{https://doi.org/10.5281/zenodo.25243398}.
\end{thebibliography}
\end{document}